# A Multidimensionally tunable Moiré Cavity Microscope

Hamid Pashaei Adl[1], Marti Struve[1], Matthias Paul[2], Christoph Bennenhei[1], Oleg A. Egorov[2], Atanu Patra[3], Subhamoy Sahoo[3], Vita Solovyeva[1], Setatira Gorji[4], Falk Eilenberger[5, 6], Naga Prathibha Jasti[7, 8], David Cahen[7], Sven Höfling[3], Ulf Peschel[2], Martin Esmann[1], Christian Schneider[1, *]

**Affiliations:**

[1]Institut für Physik, Fakultät V, Carl von Ossietzky Universität Oldenburg, Oldenburg, Germany.

[2]Institute of Condensed Matter Theory and Optics, Friedrich-Schiller-Universität Jena, Jena, Germany.

[3]Julius-Maximilians-Universität Würzburg, Physikalisches Institut, Lehrstuhl für Technische Physik, Am Hubland, Würzburg 97074, Germany; Physikalisches Institut and Würzburg-Dresden Cluster of Excellence ctd.qmat, Würzburg 97074, Germany.

[4]Instituto de Ciencia de Materiales, Universidad de Valencia (ICMUV), Valencia, Spain.

[5]Fraunhofer-Institute for Applied Optics and Precision Engineering IOF, Jena, Germany.

[6]Institute of Applied Physics, Abbe Center of Photonics, Friedrich Schiller University, Jena, Germany.

[7]Department of Molecular Chemistry and Materials Science, Weizmann Institute of Science, Rehovot, Israel.

[8]Chemistry and Physics of Materials Unit, JNCASR, Bangalore, 560064, India.

[*]Corresponding author. Email: christian.schneider@uni-oldenburg.de

**Abstract:** Moiré lattices provide a powerful route to tailoring the properties of light and matter, yet experimental platforms offering in situ control over moiré geometries remain scarce. Here, we develop an open-access Fabry-Pérot microcavity that enables continuous, high-precision control of lateral displacement, twist angle, and cavity separation between coupled photonic lattices. Real-space and angle-resolved optical micro-spectroscopy reveal the emergence and closure of Su-Schrieffer-Heeger like band gaps under lateral lattice displacement, and a twist-induced transition from delocalized to localized photonic modes. By integrating quasi-two-dimensional halide perovskites into the cavity, we realize reconfigurable moiré potentials supporting moiré polariton modes under ambient conditions, and demonstrate in-situ control of polariton transport via twist-tuning. This multidimensionally tunable platform establishes a versatile route toward room-temperature moiré polariton systems and provides a foundation for exploring emergent many-body phenomena in engineered quantum fluids.

## Introduction:

Moiré superlattices, which form when stacking two periodic structures with a relative twist or lattice mismatch, have emerged as a powerful framework for engineering the properties of light and matter in two-dimensional (2D) systems [1, 2]. A hallmark of moiré physics is the dramatic increase in lattice period [3], which provides a versatile route for band structure engineering. The ability to engineer and tune interlayer coupling in moiré systems has led to a wealth of unconventional phenomena across electronic [4–6], phononic [7], and photonic platforms [8, 9].

Photonic resonator arrays offer an especially attractive platform for exploring lattice physics in the optical domain in general, and moiré physics in particular. Compared to electronic systems, photonic lattices provide significantly better flexibility in terms of geometry and lattice design, enabling systematic realizations of tailored band structures[10]. This flexibility has facilitated the observation of diverse moiré-induced optical phenomena, including photonic flat bands [11–15], nonlinear excitations such as optical solitons [16, 17], enhanced chiral response [18–20], and hyperbolic plasmonic behavior [21]. Furthermore, the twist angle has been established as a key tuning parameter, allowing dynamically reconfigurable responses in moiré photonic crystals and metasurfaces [22–25].

In contrast to passive photonic systems that primarily manipulate externally incident light, integrating moiré photonic superlattices with optical gain media enables active devices with intrinsically engineered emission properties. For example, moiré lattices defined by nanohole patterns in emissive semiconductor membranes have demonstrated laser operation with high quality factors and reconfigurable functionalities [26, 27]. More recently, room-temperature polariton condensation has been observed in perovskite moiré flat bands[28] and twisted photonic lattices[29]. However, existing approaches to modifying the twist angle typically require the fabrication of multiple distinct static structures or rely on liquid spacers to enable relative rotation, thereby limiting the practical use of twist angle as a continuously tunable degree of freedom. The realization of an in situ tunable, cavity-based moiré platform with continuous and precise twist-angle control to emulate solid-state moiré physics therefore remains an open challenge.

Here, we present a robust reconfigurable cavity moiré platform based on a room temperature open-access Fabry-Pérot microcavity[30], which offers multiple independent degrees of freedom for continuous and high-precision tuning of the lateral displacement, twist angle, and separation between two photonic lattices. We apply real-space and angle-resolved optical micro-spectroscopy to map the emergence and closure of Su-Schrieffer-Heeger (SSH) [31, 32] like gaps in lateral displacement experiments, as well as the delocalization-to-localization transition in twist-tuning studies. Finally, by incorporating quasi-two-dimensional (quasi-2D) halide perovskite polaritons [33, 34] into this architecture, we establish a room-temperature compatible system with significant promise for exploring interacting quantum fluids in moiré-engineered potentials.

Crucially, all parameters are tuned on one and the same device, which removes the sample-to-sample variations inherent to separately fabricated structures and makes the relative registry of two lattices (lateral displacement) accessible as a parameter that has no counterpart in a single, fixed 2D-patterned mirror.

## Results and Discussion:

Our multi-dimensionally reconfigurable moiré cavity microscope is based on a room temperature open-access Fabry-Pérot microcavity. This architecture enables the controlled realization of multilayer moiré interference phenomena via independent tuning of the relative twist angle, lateral displacement, and vertical separation between photonic lattices. This level of tunability permits systematic exploration of emergent band structure modulation, spatial mode hybridization, and interference-driven localization effects in coupled optical potentials.

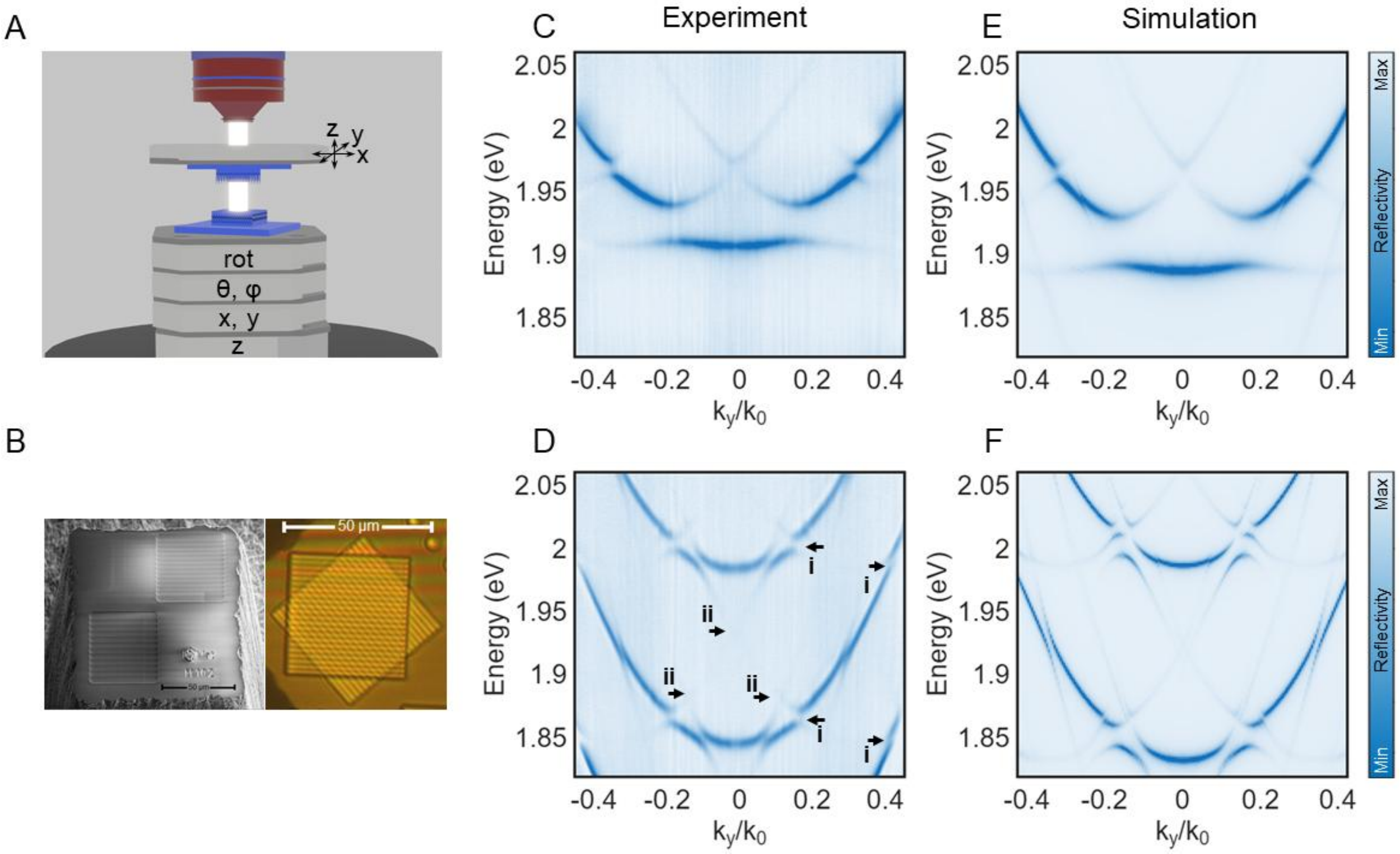

**Figure 1:Reconfigurable polaritonic moiré platform.** (A) Schematic drawing of the reconfigurable moiré platform based on a tunable open-access Fabry-Pérot microcavity incorporating one-dimensional (1D) stripe lattices on each mirror. (B) Left panel: scanning electron micrograph (SEM) of the mesa-structured DBR geometry, right panel: optical image of twisted 1D photonic lattices ($\theta=45^\circ$) patterned on the mirror substrates by focused ion beam milling. Image recorded before DBR deposition, with both patterned glass substrates stacked and imaged through the transparent glass. (C) Momentum-resolved reflectivity spectrum showing the energy–momentum dispersion of cavity modes for a single patterned mirror (period 2 µm; depth 170 nm) opposing a planar DBR. (D) Dispersion at larger cavity length (~ 4.4 µm), exhibiting band reconstruction, Brillouin-zone back-folding, and Dirac-like crossings arising from mode hybridization. Labels i and ii denote the resulting bandgaps and band crossings, respectively. (E F) Calculated reflectivity spectra corresponding to experimental measurements (C) and (D) reproducing the formation of dispersive bands, gaps, and detuning-induced hybridization.

The implementation of our cavity setup is schematically illustrated in Fig. 1A. The device consists of two opposing distributed Bragg reflectors (DBRs) composed of alternating $SiO_2/TiO_2$ dielectric layers, forming a tunable open-access microcavity separated by an air gap. As illustrated in Fig. 1B (right panel), two one-dimensional (1D) stripe photonic lattices (lattice constant 2 µm; depth ~ 85 and 170 nm) are patterned directly onto separate mirror substrates by focused ion beam (FIB) milling prior to the deposition of the dielectric mirror stack (see Supplementary Materials, Section 1.2). Both lattices are single arrays of parallel, coupled line stripes, oriented at $45^\circ$ relative to each other. Each lattice is mounted on an independent set of XYZ nano-positioning stages, enabling continuous and decoupled control of the lateral displacement and mirror separation with nanometer-scale precision. In addition, the lower assembly incorporates three angular Nano-positioners that provide tip–tilt control ($\theta$, $\varphi$) and in-plane rotation of the lattice, thereby allowing precise adjustment of the relative twist angle between the two photonic lattices. Fine angular alignment ensures parallelism between the opposing DBRs and in conjunction with the mesa-structured mirror geometry (Fig. 1B, left), this configuration permits stable operation at subwavelength mirror separations, enabling enhanced optical confinement, and strong photonic coupling between lattices.

To demonstrate the functionality of our reconfigurable moiré platform, we begin with the simplest configuration of the system: The bottom mirror incorporates a 1D photonic lattice with a lattice constant of $\Lambda = 2$ μm and a nominal lattice depth of ~170 nm (see Supplementary Figure S4 and Table S1), over which a five-pair DBRs dielectric stack is subsequently deposited. The top mirror consists of a planar DBR with an identical five-pair dielectric structure. In this simple configuration, the system supports photonic modes whose energy–momentum dispersion is shaped by the periodic structure of the patterned mirror, forming an effective 1D photonic lattice. Figure 1C presents the energy-momentum dispersion relation, measured via momentum-resolved white-light reflection spectroscopy. The spectrograph slit selects $k_x = 0$, so that the dispersion is measured along $k_y$, perpendicular to the stripes. The measured dispersion relation breaks up into well-defined dispersive bands separated by distinct gaps, and represents the well-known band structure of a 1D lattice potential, which has been studied in a variety of optical cavity systems [30, 35–37]. In this work, it provides a clear point of reference for subsequent investigations of structures comprising interlayer coupling, mode hybridization, and moiré-induced modifications to the band structure.

In the second stage of this simplified configuration, we introduce the first tuning parameter of the platform, namely the interlayer (cavity) length. As shown in Fig. 1D, controlled variation of the cavity length has two consequences. It spectrally tunes the longitudinal cavity resonance, and at the same time qualitatively modifies photon dispersion: The increase of cavity length gives rise to multiple longitudinal cavity modes with a free spectral range of 140 meV. In this regime, the conjunction with the 1D stripe potential yields an interesting effect: The dispersion now exhibits multiple bandgaps (labeled as i) and additional band crossings (labeled as ii) arising from Brillouin zone back-folding of higher-order cavity modes into the first Brillouin zone of the lattice. Thus, different longitudinal modes acquire degenerate energies and hybridize through the periodic potential, resulting in the emergence of replica bands and even avoided crossings. Additional details are provided in Supplementary Fig. S2, where the interlayer separation is tuned between two mutually perpendicular optical lattices.

Figures 1E and 1F present calculated energy–momentum band structures of the 1D photonic lattice, obtained via a self-written code based on a Rigorous Coupled Wave Analysis (RCWA) as explained in the Supplementary Text Section 2.1. The calculations are shown for the same two regimes as in the experimental spectra displayed in (C) and (D), i.e. minimal interlayer separation (short cavity) and increased cavity length. Remarkable agreement with experimental spectra is obtained demonstrating the high reproducibility of the experimental conditions.

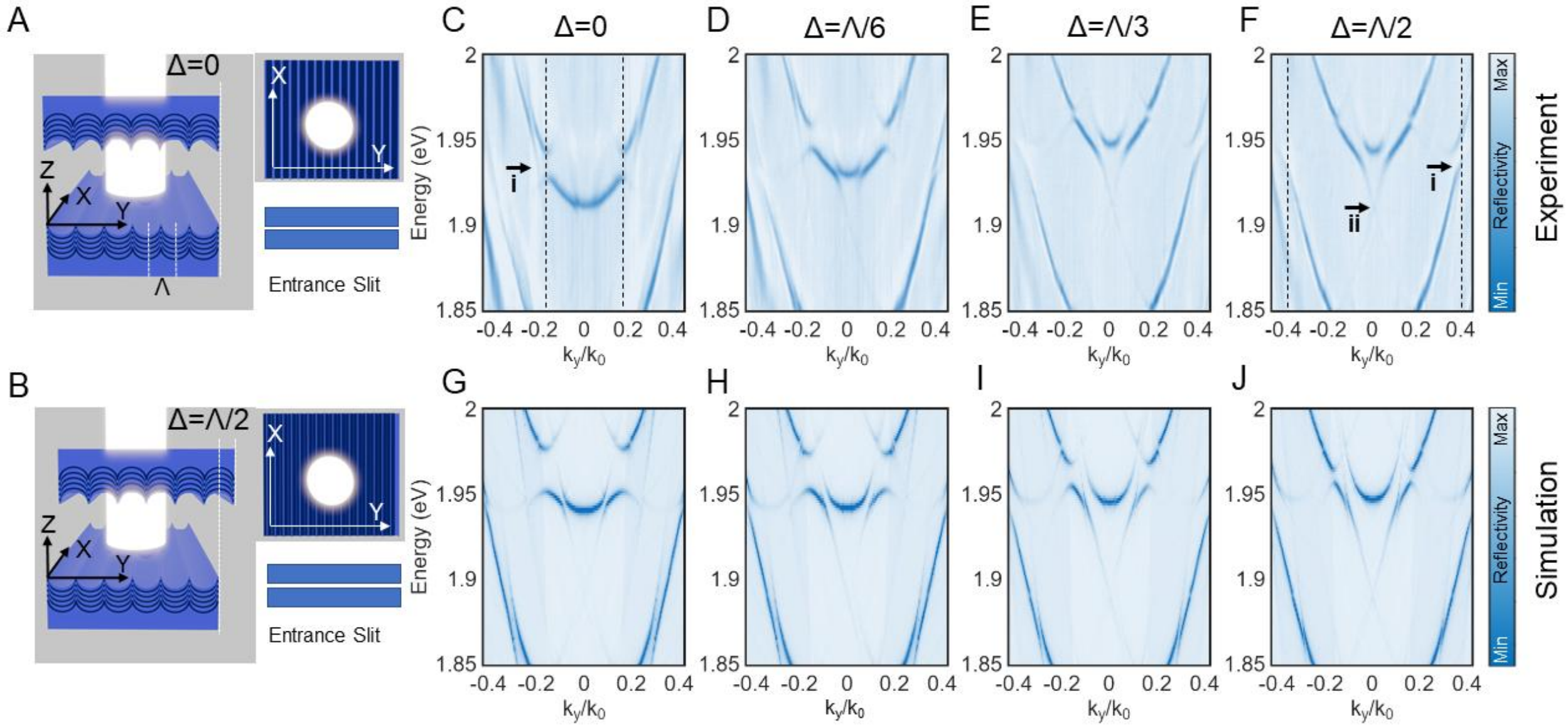

**Figure 2: Lateral displacement–driven band engineering and SSH-like gap manipulation in the reconfigurable moiré platform.** (A), (B), Schematic of two one-dimensional (1D) photonic lattices with continuously tunable relative lateral displacement $\Delta$. (C) – (F), Evolution of the dispersion from aligned (C, $\Delta = 0$) to half-period-shifted (F, $\Delta = a/2$) configurations with increasing displacement ($0 < \Delta < a/2$), showing effective period halving and redistribution of spectral weight. The primary bandgap at $k_y/k_0 \approx 0.2$ (label **i** and dashed lines in C) progressively closes, giving rise to a gapless (metallic-like) regime, followed by the opening of a secondary bandgap at $k_y/k_0 \approx 0.4$ (label **i** and dashed lines in F) for $\Delta = a/2$. Label **ii** marks the emergence of the Dirac-cone-like dispersion feature. (G) –(J), Simulations of the corresponding band structures based on the RCWA method, reproducing the experimentally observed evolution and capturing the transition from a gapped phase to a gapless regime and subsequent gap reopening.

Figure 2 illustrates a second degree of tunability in our reconfigurable moiré platform. As depicted in Fig. 2 A, B, the system now consists of two parallel 1D lattices of identical period ($\Lambda = 2$ μm), with nominal depths of ~85 nm and ~170 nm for the top and bottom lattice, respectively. The relative lateral displacement $\Delta$ is continuously swept. When the lattices are aligned ($\Delta=0$), the reflectivity spectrum exhibits a conventional photonic band structure with a well-defined first Bragg gap (labeled as i in Fig. 2C, dashed lines around $k_y/k_0 = \pm 0.2$) arising from coupling between counter-propagating Bloch modes at the Brillouin zone boundary. As the upper lattice is progressively shifted ($0<\Delta<\Lambda/2$), the relative phase between the two lattices modifies the interlayer coupling, which changes the balance between the odd and even spatial Fourier components of the local cavity length, leading to a redistribution of spectral weight in momentum space (see further discussion in Supplementary Text Section 2.2). Simultaneously, the original gap narrows and eventually closes (see Fig 2 D-F), marking a transition to an effectively metallic (gapless) photonic state, in which modes propagate without Bragg-induced backscattering. In parallel, two further effects accompany this: closure of the initial gap (labeled as i in Fig. 2C) coincides with the opening of the second gap (labeled as i in Fig. 2F, dashed lines around $k_y/k_0 = \pm 0.4$), and a systematic energy shift of the bands is observed, resulting in the emergence of a Dirac-cone-like dispersion feature (denoted as ii in Fig. 2F). Figures 2 G–J present numerical simulations based on a RCWA, corresponding directly to the experimentally measured dispersions in Fig. 2C–F. Again, the numerical calculations based on our RCWA code reproduce the experimental findings fairly well.

At a half-period displacement ($\Delta=\Lambda/2$), the odd Fourier components of the cavity cancel and the effective period halves to $\Lambda/2$ (Supplementary Text Section 2.2), at which point the second bandgap at $k_y/k_0 = \pm 0.4$ is maximally opened (dashed lines in Fig 2F). This evolution closely resembles the SSH model [31, 32], where equalizing the alternating hopping amplitudes halves the period and closes the gap; here, the lateral shift continuously tunes the ratio of the effective hopping amplitudes (see Fig 2 C-F). In the SSH model, the point of equal hopping amplitudes separates two topologically distinct phases with inverted band structures. The combined effects of period halving, mode hybridization, and cavity-mediated coupling thus produces a controllable gap inversion driven purely by geometric displacement. Supplementary Fig. S3 presents more details of the relative lateral displacement between the photonic lattices over one full lattice period ($0 \leq \Delta \leq \Lambda$), revealing a periodic evolution of the band structure characterized by repeated closing of the primary bandgaps and reopening of secondary gaps.

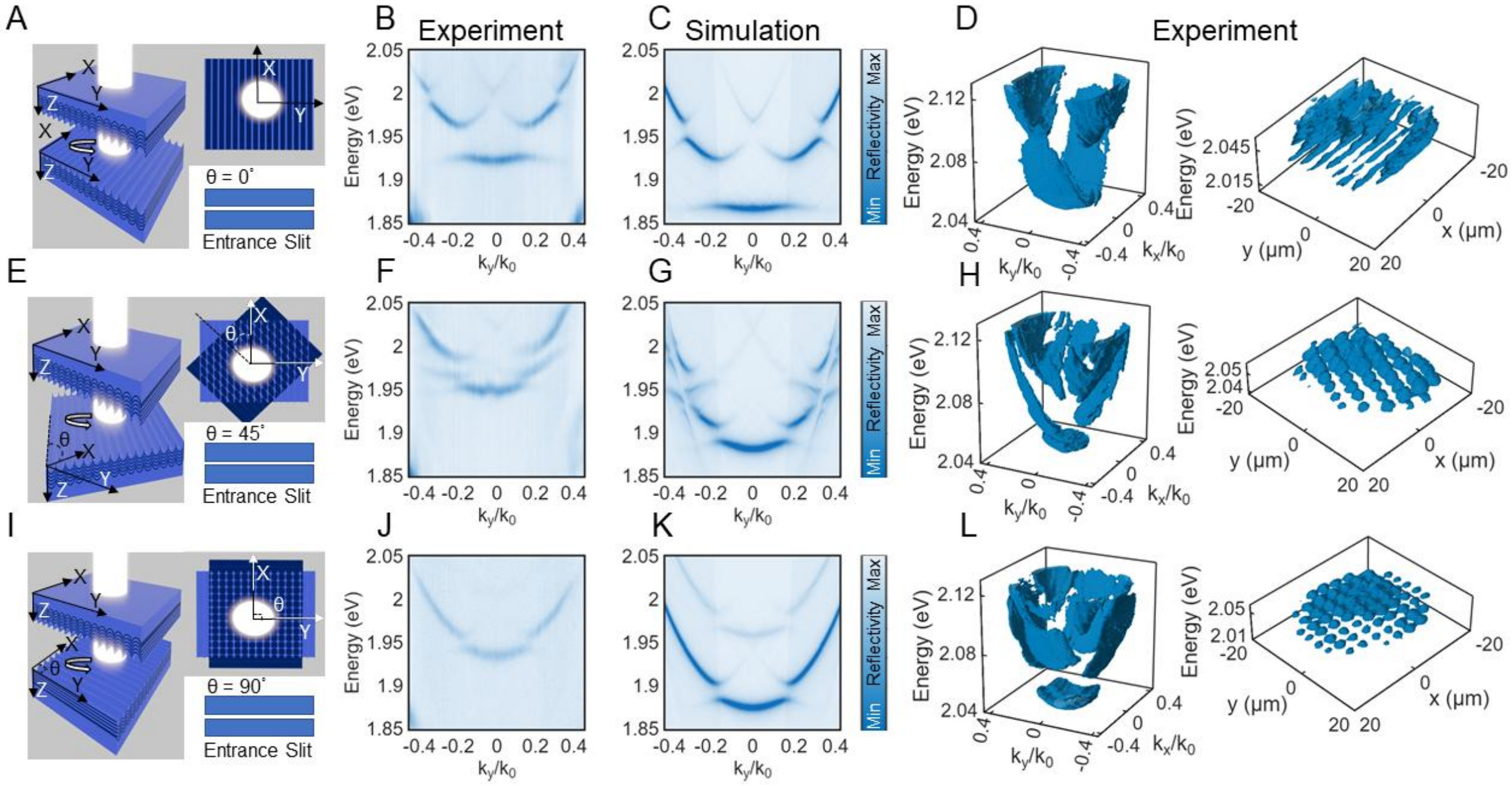

**Figure 3: Twist-angle–controlled photonic moiré superlattices.** (A), (E) and (I), Schematic of the reconfigurable platform introducing a third degree of freedom via controlled relative rotation between two 1D photonic lattices. The bottom lattice is progressively rotated with respect to the fixed top lattice from $0^\circ$ to $45^\circ$ and $90^\circ$, respectively; right panels show the corresponding top-view lattice configurations relative to the spectrograph entrance slit. (B), (F) and (J), Angle-resolved reflectivity spectra measured by Fourier imaging spectroscopy for twist angles of $0^\circ$, $45^\circ$, and $90^\circ$, corresponding to the configurations in (A), (E) and (I). (C), (G) and (K), Numerical simulations reproducing the experimentally observed dispersions, capturing the evolution from a one-dimensional band structure to moiré-induced minibands and ultimately to a two-dimensional symmetric lattice regime. (D), (H) and (L), Hyperspectral tomography combining momentum-space (left) and real-space (right) reflectivity. Momentum-space maps reveal twist-dependent bandgap formation, including anisotropic gaps at $0^\circ$, additional moiré-induced gaps at $45^\circ$, and isotropic gap opening at $90^\circ$. Real-space images show the corresponding transition from one-dimensional stripe confinement, to moiré-modulated localization, and finally to two-dimensional square-lattice mode profiles.

Finally, we introduce a third, independent degree of tunability based on controlled relative rotation between the constituent lattices, giving rise to a twisted photonic moiré superlattice with continuously reconfigurable symmetry. As illustrated in Fig. 3A, the system is initialized in a reference configuration in which the top and bottom 1D periodic lattices are in perfect angular registry, with their stripe orientations mutually parallel and the relative twist angle set to $\theta = 0^\circ$. In this geometry, the lattice stripes are oriented perpendicular to the entrance slit of the spectrograph, as depicted in the top-view schematic of Fig. 3A (right panel). The momentum-resolved reflectivity spectrum corresponding to this aligned configuration is presented in Fig. 3B. Complementary numerical simulations of the photonic band structure, shown in Fig. 3C, reproduce the experimentally measured dispersion with high fidelity, and the reasonably well quantitative agreement between experiment and theory unambiguously reflects the high degree of control of our system. In all cases the simulations incorporated the known geometrical parameters (see Supplementary Table S1) and material properties of the structure, as e.g. the form of the etched substrate as well as the surface shape of the deposited mirrors measured via an AFM scan (details are provided in Supplementary Fig. S4). The simulations used the nominal cavity length set by the nano-positioners, while small thermal and mechanical drifts in mirror separation during the measurements caused the systematic energy shift between experiment and simulation.

A three-dimensional hyperspectral tomographic characterization of the system is presented in Fig. 3D, comprising two complementary data sets: the left panel displays the momentum-resolved reflectivity spectrum, while the right panel presents real-space hyperspectral tomography of the optical intensity distribution. The momentum-space measurements reveal a pronounced and symmetry-governed bandgap opening whose spectral position and magnitude are dictated by the relative orientation of the two constituent lattices. Specifically, at $\theta = 0^\circ$, where both sublattices share y as a common periodic axis, photonic bandgaps emerge exclusively along the y-direction, a direct consequence of periodic modulation being restricted to this axis alone; the absence of structural periodicity along x gives rise to a gapless, parabolic dispersion in that direction. The complementary real-space hyperspectral tomography (right panel) further elucidates the underlying spatial mode structure: at $\theta = 0^\circ$, the optical field exhibits pronounced anisotropic localization, manifesting as stripe-like confinement fully consistent with the reduced, 1D symmetry of the aligned lattice configuration.

Upon introduction of a finite relative twist angle, the shared translational symmetry of the bilayer system is broken, giving rise to a moiré modulation that manifests as an emergent 2D lattice with finite periodicity potential capable of fundamentally reconstructing the underlying photonic band structure. As illustrated in Fig. 3E, the twist angle is systematically increased to $\theta = 45^\circ$, while the top lattice is held fixed relative to the detection axis. The superposition of the two angularly misaligned periodic potentials generates the moiré interference pattern with a period determined by both the twist angle and the lattice constant of the constituent lattices, as visualized in the real-space schematic of Fig. 3E (right panel). The experimentally measured angle-resolved reflectivity spectrum and corresponding full-wave numerical calculations are presented in Figs. 3F and 3G, respectively.

The full three-dimensional hyperspectral tomography at $\theta = 45^\circ$ is presented in Fig. 3H. In momentum space, the 45-degree twist angle induces moiré-mediated inter-band coupling, manifesting as additional bandgaps and reconstructed dispersion features along both principal momentum directions – a hallmark which is absent in the aligned reference configuration. In real space, the optical field transitions from the anisotropic stripe-like confinement observed at $\theta = 0^\circ$ to a spatially modulated pattern exhibiting moiré-driven localization. Further details are provided in Supplementary Fig. S5. A decisive control experiment was performed by replacing the structured top DBR with a planar, unpatterned DBR (Supplementary Fig. S6), thereby isolating the physical origin of the observed effects. In the absence of the top periodic lattice, all moiré-induced spectral features disappear and the dispersion reverts to that of an unperturbed single photonic lattice, conclusively demonstrating that the band reconstruction, miniband formation, and field localization arise solely from coherent optical coupling and interference between the two superimposed photonic lattices.

As illustrated in Fig. 3I, upon further rotation to $\theta = 90^\circ$, the system arrives at a second high-symmetry configuration in which the two mutually orthogonal sublattices combine to form an effective square photonic lattice with well-defined and equal periodicities along two perpendicular spatial directions, as depicted in the real-space schematic of Fig. 3I (right panel). The experimentally measured angle-resolved reflectivity spectrum and the corresponding full-wave numerical calculations are presented in Figs. 3J and 3K, respectively, confirming the emergence of a fully two-dimensional photonic band structure. The 3D tomographic characterization at $\theta = 90^\circ$ is presented in Fig. 3L. In stark contrast to the $\theta = 0^\circ$ reference configuration, where bandgap opening was confined exclusively to the y-direction reflecting the 1D symmetry of the aligned lattice, the square-lattice configuration at $\theta = 90^\circ$ exhibits simultaneous bandgap opening along both the x- and y-directions – a direct manifestation of the restored two-dimensional discrete translational periodicity. Correspondingly, the real-space optical intensity distribution undergoes a fundamental symmetry transition, evolving from the anisotropic stripe-like confinement characteristic of the 1D-aligned phase into a fully two-dimensional square-lattice localization profile, in which the field is periodically confined along both orthogonal axes. Additional details of the band structure and field localization at this configuration are provided in Supplementary Fig. S5.

Beyond reshaping the band structure, as revealed by the hyperspectral tomography plots and further illustrated in Supplementary Fig. S7, the in-situ twist control also provides direct access to the effective mass of the cavity photons (Supplementary Fig. S7). This parameter plays an important role in phenomena such as polariton condensation and flat-band physics. For aligned lattices ($\theta = 0^\circ$), along the $k_x$ direction, the lowest mode exhibits a simple parabolic dispersion featuring an effective mass of $m_{eff} = (6.32 \pm 0.40) \times 10^{-6}\ m_0$. Twisting to $\theta = 45^\circ$ gives rise to additional moiré bands and significantly flattens the lowest band, increasing the effective mass almost twofold to $(11.30 \pm 0.70) \times 10^{-6}\ m_0$. Further rotation to $\theta = 90^\circ$ transforms the dispersion into a square lattice-like bandstructure, and the effective mass decreases again to $(9.71 \pm 0.20) \times 10^{-6}\ m_0$ (Supplementary Text Section 2.3). The effective mass can thus be tuned in situ on a single device, without fabricating separate samples.

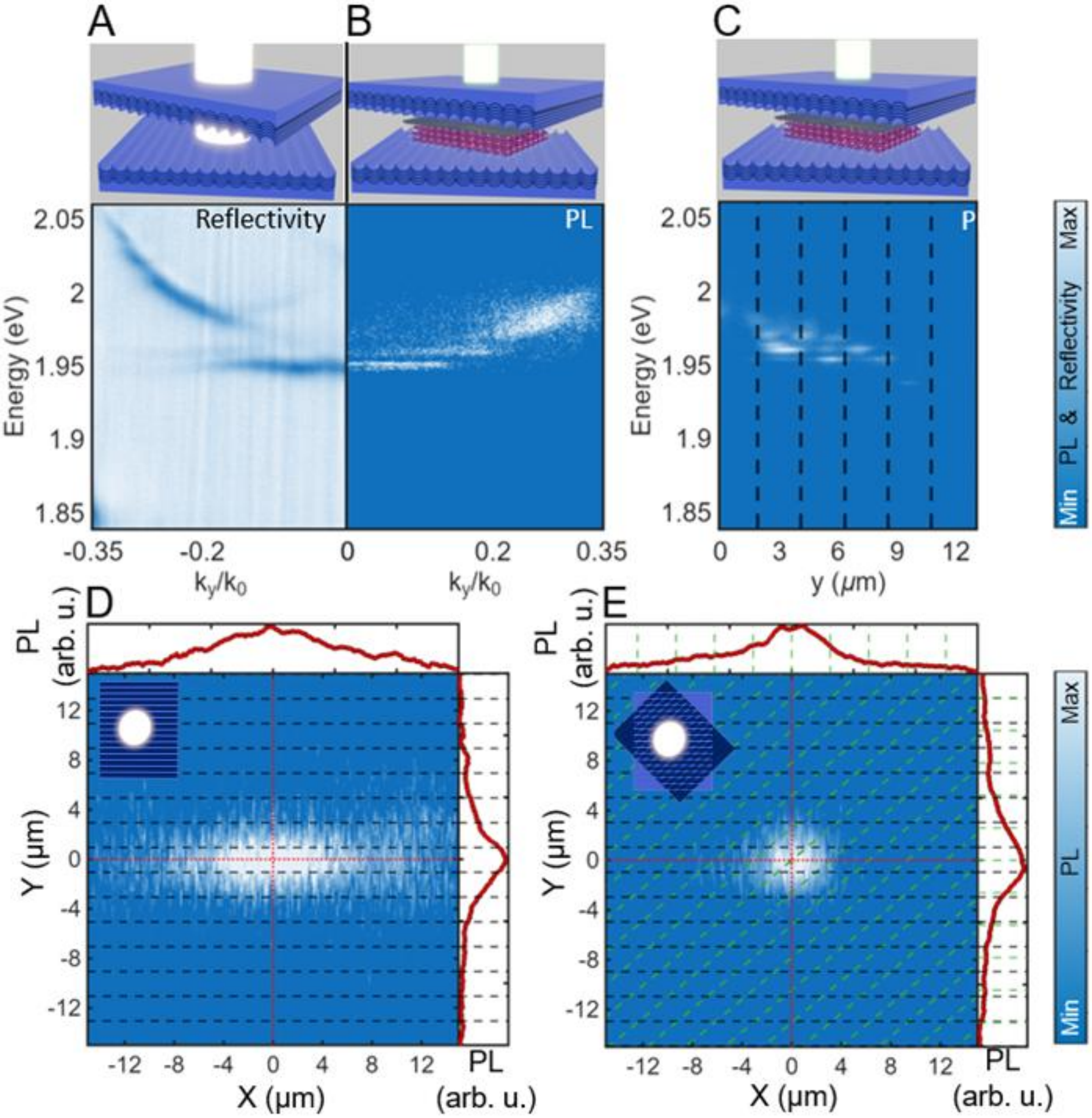

**Figure 4: Moiré polaritons in a reconfigurable photonic platform.** (A), (B) Comparison of photonic (A) and polaritonic (B) band structures for analogous twisted ($\theta=30^\circ$) bilayer lattice configurations. In the photonic case, moiré modulation induces minibands and band reconstruction; in the strong-coupling regime, the polaritonic dispersion exhibits corresponding moiré-induced features, indicating that hybrid light–matter states inherit the superlattice potential. (C) Real-space PL imaging of polaritonic modes, revealing spatial localization governed by the moiré superlattice. The emission intensity follows the superlattice modulation, with dashed lines marking the orientation of the top lattice stripes. (D), (E) Real-space PL images of polaritons excited with a small laserspot (~4 μm) for twist angles of $\theta = 0^\circ$ (D) and $\theta = 45^\circ$ (E), showing propagation along the stripes over ~18 μm for aligned lattices and localization around the excitation spot for the twisted configuration. Dashed lines mark the orientation of the lattice stripes, red dotted lines indicate the positions of the PL profiles shown on the top and right of each panel, and insets show the lattice orientation.

Lastly, we demonstrate that our twist-tunable moiré cavity device is fully compatible with studies of active materials, even in the regime of coherent light-matter coupling. To this end, we integrated a sheet of quasi-2D hybrid perovskite, $(BA)_2(MA)_2Pb_nI_{3n+1}$ ($n = 3$) (thickness ~250 nm) to enable active optical probing via photoluminescence (PL). This material exhibits a strong excitonic resonance with a PL emission centered around 2 eV (Supplementary Fig. S8), and, arising from its layered structure, features a very high exciton binding energy in excess of 100 meV [34]. This integration transforms the passive photonic structure into an active light-emitting system, enabling direct access to the dispersion through PL measurements in addition to reflectivity. Importantly, the strong oscillator strength and nonlinear response of the excitonic medium provide a route toward realizing interacting photonic states, including exciton–polaritons in the strong-coupling regime. As such, the platform transforms into a testbed for investigating nonequilibrium quantum fluid phenomena–such as bosonic condensation, superfluidity, and collective many-body effects–in a reconfigurable moiré potential landscape.

Supplementary Fig. S8C demonstrates the formation of exciton–polaritons, as evidenced by the emergence of a well-defined lower polariton branch in the measured dispersion. After establishing operation in the strong-coupling regime, the planar top mirror is replaced by a second, identical 1D photonic lattice incorporating an 8.5 pairs DBR stack, thereby enabling the realization of a fully reconfigurable bilayer lattice system. The top lattice is aligned such that its stripe orientation is perpendicular to the detection slit, while the bottom lattice is rotated by $30^\circ$ with respect to the top layer, introducing a controlled twist angle and thus a moiré superlattice potential.

Figures 4A and 4B present a direct comparison between the purely photonic and the polaritonic band structures under analogous geometric configurations. In Fig. 4A, where both mirrors host identical lattices with the same periodicity, the relative twist generates a moiré modulation, manifested as the emergence of additional minibands and bandgap reconstruction in the photonic dispersion. In Fig. 4B, the lattice orientations remain unchanged, but the cavity is engineered for strong coupling by employing high reflectivity mirrors and embedding the excitonic medium. In this regime, the polaritonic dispersion exhibits analogous moiré-induced band reconstruction, demonstrating that the hybrid light–matter states inherit the underlying superlattice potential. The excellent agreement between PL and reflectivity measurements confirms the robustness of the moiré band formation in both passive and active regimes. Figure 4C further presents real-space resolved PL spectroscopy, directly revealing spatial variation of the polaritonic modes within the same range as the reconstructed moiré bands. The observed intensity distribution follows the superlattice modulation, indicating moiré-induced confinement of polaritons. Here, the dashed lines denote the orientation of the top lattice stripes, highlighting the correlation between lattice geometry and the resulting spatial mode structure.

Figures 4D and 4E highlight the capability of the device for in-situ control of polariton transport: In both cases, the polaritons are excited non-resonantly with a small spot (~4 µm), and the PL is imaged in real space. For a relative twist angle of $\theta = 0^\circ$ (Fig. 4D; see Fig. 3A), the polariton cloud expands along the stripes over approximately 18 µm, whereas for $\theta = 45^\circ$ (see Fig. 4E) the polaritons remain localized around the excitation spot, which is fully consistent with the band flattening observed at this twist angle (Supplementary Fig. S7). Here, the dashed lines denote the orientation of the lattice stripes, and the red dotted lines indicate the positions of the PL profiles shown on the top and right of each panel. Collectively, these results demonstrate that the platform enables controllable engineering of moiré polaritonic bands and their associated real-space localization, opening a pathway toward exploring interacting quantum fluids in tunable optical superlattices.

In summary, the presented platform opens multiple directions for advancing moiré polaritonics and nonequilibrium quantum many-body physics. The high degree of tunability enables exploration of band structure reconstruction, flat-band formation, and localization phenomena as a function of twist angle and lattice registry. In particular, in-situ tuning of the effective mass and the twist-induced switching between polariton propagation and localization in a single device enable systematic studies that are impractical with sets of separately fabricated structures, such as continuous searches for flat-band configurations or the twist-angle dependence of polariton transport. Since room-temperature polariton condensation has already been demonstrated in the same quasi-2D perovskite in an open cavity [33], such studies are within direct reach. Future work can target the observation of collective phases such as polariton condensation, superfluidity, and correlated states in engineered moiré landscapes under ambient conditions. Integration with electrical control, strain tuning, or hybrid material stacks could further expand functionality and enable dynamic modulation of interactions. Beyond fundamental studies, the approach offers prospects for polaritonic devices exploiting reconfigurable potentials, including low-threshold coherent light sources, optical simulators, and platforms for studying nonlinear and topological photonic states.

**Acknowledgments:** We acknowledge fruitful discussions with Dimitros Trypogeorgos. The work was funded by the European Union (ERC, Dual-Twist (101170213)). Views and opinions expressed are however those of the authors only and do not necessarily reflect those of the European Union or the European Research Council. Neither the European Union nor the granting authority can be held responsible for them.

Funded (in part) by the Deutsche Forschungsgemeinschaft (DFG, German Research Foundation) under Germany's Excellence Strategy - EXC 3051/1 "NaviSense" – project number 533653176. Support by the German Research Foundation (DFG) for funding the WiTec Alpha300RA AFM INST 184/222-1 FUGG is acknowledged. The Würzburg team gratefully acknowledge financial support by the Free State of Bavaria, by the DFG through the Würzburg-Dresden Cluster of Excellence ctd.qmat - Complexity, Topology and Dynamics in Quantum Matter (EXC 2147, project-id 390858490) and the German Federal Ministry of Research, Technology and Space (BMFTR) within the project MHLASQU (FKZ: 13N16027).

**Author contributions:** Conceptualization: CS, ME, OE

Investigation: HPA, MS, CB, MP, OE, VS

Visualization: HPA, MS, SG

Resources and Sample Technology: AP, SS, FE, NPJ, DC, SH

Data curation: HPA, MS

Funding acquisition: CS

Project administration: CS

Supervision (Experiment): CS, ME; Supervision Theory: UP

Writing – original draft: HPA

Writing – review & editing: HPA, CS, ME, SH, UP